\documentclass[a4paper,11pt]{article}

\pdfoutput=1 
\usepackage{cite}
\usepackage{jheppubmod}
\usepackage{enumitem}
\usepackage{amsmath}
\usepackage{tensor}
\usepackage{physics}
\usepackage{graphicx}
\usepackage{amsfonts} 
\usepackage{amssymb}
\usepackage[dvipsnames, svgnames, x11names ]{xcolor}
\usepackage{color}
\usepackage{braket}
\graphicspath{ {./1 /} }
\usepackage{subcaption}
\usepackage{graphicx}
\usepackage[T1]{fontenc} 
\usepackage{tikz}
\usepackage{physics}
\usepackage{amsmath}
\usepackage{dsfont}

\usepackage{graphicx}
\usepackage{bbold}
\graphicspath{ {./1 /} }
\colorlet{mygreen}{green!80!black}

\usepackage{tikz}
\usepackage{amsmath} 
\usepackage{mathrsfs} 
\usepackage{xfp} 
\usepackage[outline]{contour} 
\usetikzlibrary{decorations.markings,decorations.pathmorphing}
\usetikzlibrary{angles,quotes} 
\usetikzlibrary{arrows.meta} 
\contourlength{1.4pt}

\tikzset{>=latex} 
\colorlet{myred}{red!80!black}
\colorlet{myblue}{blue!80!black}
\colorlet{mygreen}{green!80!black}
\colorlet{mydarkgreen}{green!30!black}
\colorlet{mydarkred}{red!50!black}
\colorlet{myveryred}{red!30!black}
\colorlet{mydarkblue}{blue!50!black}
\colorlet{mylightblue}{mydarkblue!6}
\colorlet{mypurple}{blue!40!red!80!black}
\colorlet{mydarkpurple}{blue!40!red!50!black}
\colorlet{mylightpurple}{mydarkpurple!80!red!6}
\colorlet{myorange}{orange!40!yellow!95!black}
\tikzstyle{cone}=[mydarkblue,line width=0.2,top color=blue!60!black!30,
                  bottom color=blue!60!black!50!red!30,shading angle=60,fill opacity=0.9]
\tikzstyle{cone back}=[mydarkblue,line width=0.1,dash pattern=on 1pt off 1pt]
\tikzstyle{world line}=[myblue!60,line width=0.4]
\tikzstyle{world line t}=[mypurple!60,line width=0.4]
\tikzstyle{particle}=[mygreen,line width=0.5]
\tikzstyle{photon}=[-{Latex[length=4,width=3]},myorange,line width=0.4,decorate,
                    decoration={snake,amplitude=0.9,segment length=4,post length=3.8}]
\tikzstyle{singularity}=[myred,line width=0.6,decorate,
                         decoration={zigzag,amplitude=2,segment length=6.17}]
\tikzset{declare function={%
  penrose(\x,\c)  = {\fpeval{2/pi*atan( (sqrt((1+tan(\x)^2)^2+4*\c*\c*tan(\x)^2)-1-tan(\x)^2) /(2*\c*tan(\x)^2) )}};%
  penroseu(\x,\t) = {\fpeval{atan(\x+\t)/pi+atan(\x-\t)/pi}};%
  penrosev(\x,\t) = {\fpeval{atan(\x+\t)/pi-atan(\x-\t)/pi}};%
  kruskal(\x,\c)  = {\fpeval{asin( \c*sin(2*\x) )*2/pi}};
}}

\title{\boldmath Averaging over ultrafilters and the spectral form factor}

\author{Eyoab Bahiru}
\affiliation{Department of Physics, Technion,\\
Haifa 32000, Israel}

\emailAdd{joabdej@gmail.com}

\abstract{In \cite{Bahiru:2026gjd}, we proposed an averaging procedure that would account for spacetime wormholes and baby universes in the standard examples of the AdS/CFT duality. This is a procedure where we generalized the large $N$ limit to an ultralimit along a free ultrafilter (on $\mathbb{N}$) to include observables whose expectation values continue to be erratic in $N$ (i.e, erratic fluctuations are not suppressed), as $N$ increases. This generalization leads to distinct superselection sectors at infinite $N$ and we proposed that the bulk gravitational path integral reproduces an average of the observables in these sectors with the appropriate measure. In this article, we discuss a prototypical example of an observable that receives wormhole contribution, the spectral form factor. We discuss how the ramp and the plateau emerge in our averaging procedure and discuss what possible structures it implies in the black hole sector of a large $N$ holographic CFT.}

\begin{document}
\maketitle
\flushbottom

\section{Introduction}
\label{sec:intro}

Spacetime wormholes are connected geometries whose universal cover has multiple asymptotic boundaries. A geometry with  already multiple boundary components has a universal cover with multiple asymptotic boundaries, so, this statement applies to such geometries too. Some time ago, it was noticed that such geometries can be understood as introducing randomness in the effective description of a quantum theory of gravity, when they are small compared to the scale of the effective field theory \cite{Coleman:1988cy,Klebanov:1988eh}. An excellent arena to explore this is the AdS/CFT correspondence, which is expected to provide a non perturbative definition of a quantum theory of gravity. In some low dimensional examples (these are not standard examples however) of the duality, for example JT gravity, which is a two dimensional quantum gravitational theory of (locally) rigid hyperbolic spaces, such geometries have led to a dual description as a random matrix ensemble, where the random matrix plays the role the Hamiltonian of the boundary SYK model\cite{Saad:2019lba}. 

In higher dimensions, it has been argued \cite{Schlenker:2022dyo,Bahiru:2026gjd} that only boundary observables that are chaotic in the parameters of the theory receive contributions from spacetime wormholes. A parameter that is always present in all examples of AdS/CFT (and the only one present for AdS$_{7} \cross \mathbb{S}^4$ and AdS$_{4} \cross \mathbb{S}^7$) is $N$, which corresponds to some negative power (that depends on the specific theory) of Newton's gravitational constant, $G_N$, of the bulk theory. Thus, observables that are chaotic in $N$ can receive contributions from spacetime wormholes. On the other hand, for chaotic observables whose erratic fluctuations are not suppressed when $N$ increases, their large $N$ limit is not well defined (if the fluctuations are suppressed, the spacetime wormholes will also be similarly suppressed). At this point, one faces a puzzle. Since the semiclassical gravitational path integral computes only smooth functions of $N$ in the large $N$ limit, how are observables erratic in $N$ expected to have a connected part that is computed by spacetime wormholes? 

In \cite{Bahiru:2026gjd} we argued that even though the standard large $N$ limit of these expectation values and partition functions is not well defined, their ultralimit is always well defined (for suitably normalized sequences), and in particular the ultralimit along a free ultrafilter (on $\mathbb{N}$) generalizes the standard large $N$ limit in AdS/CFT. These ultralimits are systematic ways of organizing convergent subsequences of otherwise non convergent sequences. For a particular choice of free ultrafilter, the ultralimit assigns one of the limit points of each sequence, simultaneously for all observables and in a way that is compatible with sums and products, see \cite{Bahiru:2026gjd} for a physicist friendly introduction of these objects. 

However, there are far more than necessary free ultrafilters on $\mathbb{N}$ (their cardinality is much larger than that of the continuum). Therefore, we also introduced physically distinguished free ultrafilters (more precisely, equivalence classes of free ultrafilters) which are free ultrafilters that lead to physically distinct large $N$ limits of the boundary theory. These are analogous to the distinct effective theories (superselection sectors or $\alpha$ sectors) of a quantum theory of gravity in the sense of \cite{Coleman:1988cy,Giddings:1988cx} and \cite{Marolf:2020xie}. We proposed then, the bulk gravitational path integral computes an average over these distinct theories over the space of physical (physically distinguishable) free ultrafilters. More precisely, the semiclassical gravitational path integral involving spacetime wormholes computes the average of the ultralimits of the chaotic observables along the physically distinguishable free ultrafilters with the appropriate measure. In simple words, for a given ultrafilter, the ultralimit of a product of observables factorizes. After averaging, products of observables that are chaotic in $N$ can have a connected part, which is the contribution of spacetime wormholes. Following the proposal, we also discussed the emergence of baby universes in the states introduced by Antonini, Sasieta and Swingle \cite{Antonini:2023hdh}.

In this article, we apply our proposal to an observable that is well known to receive wormhole contributions, called the spectral form factor, $Z_{f,N}(t)Z_{f,N}(t)^*$. For the canonical case this was introduced in the black hole context in \cite{Papadodimas_2015}. We will mostly focus on the micrcanonical case, even though we also discuss this observable for the canonical ensemble and a related observable called the return probability, for heavy states with a horizon. The canonical observable can be recovered from the microcanonical observable by integrating over the window center $E_0$ with a weight $e^{-2\beta E_0}$. For early times, the dominant bulk saddle is the disconnected Euclidean black hole. However, at late times, the boundary quantity behaves erratically in $N$ \cite{Kudler-Flam:2026nzz}, with fluctuations that will not decay after the appropriate normalization. These late time behaviors are characterized as the ramp and the plateau of the spectral form factor. For the microcanonical ensemble, a bulk wormhole saddle that is associated with the ramp called the double cone was found \cite{Saad:2018bqo,Chen:2023hra}. 

We focus on the regime where the normalized partition function, $z_N(\tau)$ where $\tau$ is appropriately rescaled time, oscillates wildly in $N$. We identify the measure on the physically distinguishable free ultrafilters for which the average of the ultralimits of
$|z_N(\tau)|^2$ reproduces the ramp. For fixed $\tau$ this is a measure on the set of limit points of the sequence $(z_N(\tau))_{N\in\mathbb{N}}$ in $\mathbb{C}\cup\{\infty\}$, which is the Gelfand spectrum of the algebra generated by the sequence, modulo sequences that vanish at large $N$. This measure can also be extended to include the plateau. Finally we discuss what our averaging procedure implies for a possible existence of structures similar to the Gutzwiller trace formula and Hannay–Ozorio de Almeida Sum Rule in the black hole sector of a holographic CFT \cite{Liu:2026fnd}. 

In the coming section, we discuss the early time behavior. We set our notations first by briefly reviewing some of the quantities that we will be interested in and discuss an easier example to better understand the measure on the physical free ultrafilters. In section \ref{ramp}, we discuss the emergence of the ramp and the plateau. In section \ref{altme}, we discuss an alternative view on the measure related to Gutzwiller trace formula and Hannay–Ozorio de Almeida Sum Rule like structures.

\section{Early time behavior}\label{etb}

Consider a holographic CFT (for example $\mathcal{N}=4$ super Yang Mills theory with $SU(N)$ gauge group in $4d$) defined on $\mathbb{R}\cross \mathbb{S}^{d-1}$ at some large but finite value of $N$ (or the central charge that appears in the stress tensor OPE). Then we take a look at a slightly generalized form of the partition function,
\begin{equation}
   Z_{f,N}(t)= \text{Tr}\big(f(H_N)e^{iH_N t}\big)
\end{equation}
where $f$ is some regulator function. For the canonical partition function, $f(x)=e^{-\beta x}$ with $\beta$ corresponding to a temperature above the Hawking-Page temperature, whereas for the microcanonical version of the partition function we have $f(x)=e^{-(x-E_0)^2/2\sigma^{2}}$ for big enough energy $E_{0}$ (i.e, order $N^2$ when the boundary theory is $\mathcal{N}=4$ super Yang Mills theory) and $\sigma\sim O(1)$. It is more explicitly expressed in terms of a sum over the energy eigenvalues,
\begin{equation}\label{dis}
    \sum_{i}f(E_{i})\;e^{iE_it}
\end{equation}
This is also the form of the return amplitude of any state in the CFT, which is given by $\langle\Psi(0)|\Psi(t)\rangle$, where $\ket{\Psi(0)}=\sum_{i}c_i \ket{E_i}$ and therefore $f(E_{i}) = |c_{i}|^2$. 

More generally we can write,
\begin{equation}
    Z_{\mu,N}(t) = \int_{0}^{\infty} e^{iEt}\;d\mu(E)
\end{equation}
where $\mu$ is some finite measure which may be continuous or discrete like \eqref{dis}. In particular we get back $Z_{f,N}$ (or the return amplitude) if we take
\begin{equation}\label{discden}
    d\mu(E)= \rho(E)\;dE= \sum_{n}f(E)\delta(E-E_{n})\; dE,
\end{equation}
assuming non degenerate spectrum. As we can see above, $Z_{f,N}$ and the return amplitude have a measure with a density that is not smooth\footnote{More precisely the measure is not continuous with respect to the Lebesgue measure. In particular it is an atomic measure. Absolutely continuous measures are  measures that are continuous with respect to the Lebesgue measure, like the one we get from a bulk computation in AdS/CFT.}. 

One of the standard quantities used to illustrate the subtleties involved is the Cesàro time average (usually called the time average) of $|Z_{\mu,N}(t)|^2$,
\begin{equation}
    \frac{1}{T}\int_{0}^{T}|Z_{\mu,N}(t)|^2 \;dt= \int \frac{e^{i(E-E')T}-1}{i(E-E')T}\;d\mu_N(E)d\mu_N(E').
\end{equation}
We see that when $E\neq E'$, the limit $T\rightarrow\infty$ gives zero. In particular, any possible non zero contribution is coming from the diagonal components. Therefore in the $T\rightarrow\infty$ limit, the above equation reduces to 
\begin{equation}\label{infinitet}
    \int_{E=E'} d\mu_N(E)d\mu_N(E') = \int \delta_{E,E'}\;d\mu_N(E)d\mu_N(E')
\end{equation}
where $\delta_{E,E'}$ is the Kronecker delta function. It is now clear that if the measure $\mu_N(E)$ has a discrete density like \eqref{discden}, we would get\footnote{This result goes by the name Wiener's theorem. In addition, we properly normalize our quantities, this quantity is exponentially small.}
$
    \sum_i f(E_i)^2.
$ This produces what is called the plateau for the spectral form factor. On the other hand, if $\rho(E)$ was a smooth function\footnote{That is, $\rho$ is continuous with respect to the Lebesgue measure} of $E$, the limit will be zero since $\int \rho(E)\;\delta_{E,E'}\;dE = 0$. 

It was noticed early on that, even though the boundary density given above is not smooth\footnote{For the return amplitude, this is true for states $\ket{\Psi}$ with a horizon\cite{Festuccia:2006sa}.}, the density one would recover from the leading bulk saddle (in the large $N$ limit) is smooth. This mismatch has been a precursor to several important questions (like Maldacena's version of the information paradox  \cite{Maldacena:2001kr}) and other developments \cite{Cotler:2016fpe}. One has to recall that the leading bulk saddle is a large $N$ solution therefore the smooth measure we get from the bulk is correct only in the large $N$ limit of the bulk theory. Thus, to get a match between the bulk and the boundary, we should either take the large $N$ limit of the time average or do the following: Note that for our examples, the difference between near by energy eigenvalues decays exponentially fast in the entropy (like $e^{-N^2s}$ for $\mathcal{N}=4$ super Yang Mills theory with $s$ order one) as $N$ increases. Therefore, rather than taking $T$ to infinity, if we consider it to be relatively small, particularly, $T$ grows only sub-exponentially in the entropy as $N$ increases, then our expectation of a match between the bulk (with its smooth measure) and the boundary quantities would be a justified expectation.

Let's take a look at $Z_{\mu,N}(t)$ at early times\footnote{The time scales we are considering here are much smaller than the time scales discussed above. The deviation from the smooth coarse grained approximation comes at smaller scales than $e^{S}$. For instance for the microcanonical, this time scale (called dip time) is really $O(N)$ (assuming contributions from atypical states, like BPS states, do not it bigger), while for the canonical ensemble when $t=O(\beta)$, metric of the analytically continued Euclidean black hole will be `unallowable' \cite{Kontsevich:2021dmb,Witten:2021nzp} and ceases to be the dominant contribution \cite{Barbon:2026tri}.}. After expanding $e^{iE_it}$, we can rewrite it, to second order in $t$, as,
\begin{equation}\label{smoothme}
    Z_{\mu,N}(t)\approx Z_{\mu,N}(0)\; e^{i\braket{H_{N}}t-\Delta^{2}t^2/2}
\end{equation}
where $\braket{H_{N}} =\frac{\text{Tr}\big(f(H_N)\; H_N\big)}{\text{Tr}(f(H_N))}$ and $\Delta^2= \braket{H^2_N}-\braket{H_N}^2$, thus $\Delta=\sigma$ for the microcanonical case.

We can now Fourier transform the right hand side of the above equation and get an approximate measure for $Z_{\mu,N}(t)$ valid for early times, with a smooth density. More explicitly,
\begin{equation}\label{smoothden}
    d\mu_N^G(E)=\frac{Z_{\mu,N}(0)}{\sqrt{2\pi}\Delta} e^{-(E-\braket{H_N})^2/2\Delta^2}\;dE
\end{equation}
Once we get this smooth measure (within the Gaussian window), we can now compare the bulk and boundary quantities by taking the large $N$ limit of $\mu_N$, for $t<<\beta$ in the case of the canonical ensemble. If we denote the left hand side of \eqref{smoothme} (including the higher order terms in $t$) by $\mathcal{Z}$, then the matching with the bulk goes as log$\mathcal{Z}|_{t=0}=-I_{bulk}(\beta)$ and $(-1)^{n+1}\partial_\beta^nI_{bulk}(\beta)$ are to be matched with terms of order $n$ in $t$. $I_{bulk}(\beta)$ is the Euclidean AdS-Schwarzchild black hole action at the inverse temperature $\beta$. For the microcanonical ensemble, if $\beta$ is related to $E_0$ by Tr$(e^{-\beta H_N}H_N)=$ Tr$(e^{-\beta H_N}) E_0$, then the leading term corresponds to $\beta E_0-I_{bulk}(\beta)$ while the first order term will be $E_0 +\beta\sigma^2$. As we said above, the second order term will be $-\sigma^2/2$ and higher order terms are vanishing for large $N$. This matching, for example, how quantities on each side scale with $N$, has been discussed by several authors in \cite{Gibbons:1977mu,Hawking:1982dh,Witten:1998zw,Cotler:2016fpe,Barbon:2026tri,Brown:1992bq,Marolf:2018ldl,Saad:2018bqo} and in \cite{Bahiru:2023zlc,Cooper_2019,Balasubramanian:2022gmo} for heavy states. However, we note that these quantities do not have a large $N$ limit, strictly speaking. The black hole geometry is the bulk dual in the limit $G_N\rightarrow 0$, and its action scales with $1/G_{N}$ (for instance, in $AdS_3\cross \mathbb{S}^3\cross T^4$ or $AdS_5\cross \mathbb{S}^5$). From the boundary side, $\braket{H_N}$ also grows with $N$ (scales with $N^2$ for $\mathcal{N}=4$ super Yang Mills for example). 

A better behaved object would be 
\begin{equation}
    \left|\frac{Z_{\mu,N}(t)}{Z_{\mu,N}(0)}\right|^2 \approx e^{-\Delta^2t^2}.
\end{equation}
Even this object does not have a non trivial large $N$ limit for the canonical case, since $\Delta^2$ is also divergent in the limit (it is $O(N^2)$ for $\mathcal{N}=4$ super Yang Mills). Thus, the above object is convenient for the microcanonical example or the heavy state with $O(1)$ variance in energy\footnote{An example for such a state would be a light field excitation on an energy microstate at high energies, like the case considered in \cite{Maldacena:2001kr}.}. 

Following the proposal of \cite{Bahiru:2026gjd}, the bulk gravitational path integral computation is given by first considering the generalized large $N$ limit of the boundary quantities, which is the ultralimit along some free ultrafilter on $\mathbb{N}$, then averaging over them. As we have mentioned, for the `nicer' states, the standard large $N$ limit already exists, and therefore any ultralimit along a free ultrafilter $p$ agrees with it. Therefore, as expected, the averaging procedure does not modify the early time behavior of $ \left|\frac{Z_{\mu,N}(t)}{Z_{\mu,N}(0)}\right|$.

As a simpler example for the question about a measure in the space of physically distinguishable free ultrafilters, we discuss the quantity $\frac{Z_{\mu,N}(t)}{Z_{\mu,N}(0)}$ itself, rather than its norm. As we said, the early time behavior has a well defined large $N$ limit, so considering ultralimits will not give us anything novel. But one point in which the ultralimit makes the difference is that now $e^{i\braket{H_N}t}$ has a large $N$ ultralimit for any $t$, even though $\braket{H_N}$ depends on $N$. Note that for $\mathcal{N}=4$ SYM for instance,
\begin{equation}
    \braket{H_N} \sim N^2\;F + F_1 + O(1/N)
\end{equation}
where $F$ and $F_1$ are order one quantities. Thus, the sequence $ \braket{H_N} $ defines $[N^2]_pF + F_1$, where $[N^2]_p$ is the infinite hyperreal number which is an equivalence class of $(1,4,9,\cdots, N^2,\cdots)$\footnote{More precisely, it is in an equivalence class with respect to the free ultrafilter $p$, i.e, $\{n|a_n=b_n\}\in p$ where $a_n$ is any other sequence and $b_n$ is the sequence above we have just stated.}. However, since $e^{it N^2\;F}$ is a bounded sequence in $N$ with $|e^{it \braket{H_N}}|=1$, its ultralimit will not be an infinite number rather, for a given $t\neq0$
\begin{equation}
    \lim_{N\rightarrow p}e^{i\braket{H_N}t} = e^{i\braket{H_p}t}=\text{st}(e^{it[N^2]_pF}) \in \mathbb{S}^1
\end{equation}

Following Weyl's equidistribution theorem, the sequence $\braket{H_N}t$ mod $2\pi$ is equidistributed on the unit circle for almost every $t>0$. Therefore, the distinct limit points, which are denoted above as $e^{i\braket{H_p}t}$ fill all of $\mathbb{S}^1$ for almost every $t>0$. On the other hand, we have a canonical measure on $\mathbb{S}^1$, which is the Haar measure. Since the sequence visits every arc with a frequency given by the Haar
measure, we take the averaging over physically distinguishable free ultrafilters (see the next section or \cite{Bahiru:2026gjd}) to be averaging over $\mathbb{S}^1$ with the Haar measure. That is, for almost all $t>0$, 
\begin{equation}
    \int \lim_{N\rightarrow p} e^{i\braket{H_N}t}\; d\mu(p) = \int_0^{2\pi}e^{i\theta }\frac{d\theta}{2\pi} =0.
\end{equation}
However, this is not true for some special $t=t_k$, for an integer $k$. For $t_k = 2\pi k/F$, $e^{i\braket{H_N}t_*}$ is always $1$, for any value of $N$. Therefore, its average is also $1$. These times, $t_k$'s, correspond to a set of measure zero, and encode what the leading term, $F$, in the energy of the bulk solution is. The ultralimit does not give a well defined measure for the cases where $\Delta$ diverges with growing $N$, like the canonical ensemble. From now on we will focus on the cases where $\Delta$ does not diverge in the large $N$ limit. We see that the early time behavior of the bulk and the boundary agree, which also agrees with the behavior of the ultralimit along a free ultrafilter and any averaging with reasonable measure.

\section{The ramp and plateau}\label{ramp}

We want to explore the regime where we can cleanly see the discreteness of the energy levels while we consider the large $N$ limit, i.e, time scales $t \sim e^{S(E_0)}$, where $S(E_0)= O(N^2)$ in $\mathcal{N}=4$ super Yang Mills for instance. Thus, we define 
\begin{equation}
    \tau = \frac{e^{-S}t}{2\pi},
\end{equation}
and replace it inside $Z_{\mu,N}$ so that the time scales we are considering now depend on $N$. The prefactor $2\pi$ is added for convenience, $2\pi e^{S}$ is the time conjugate to the energy level spacing, usually called Heisenberg time. The product of the measures as we compute $|Z_{\mu,N}(\tau)|^2$ will be the following 
\begin{equation}\label{promes}
    d\mu_N(E)d\mu_N(E+\omega)= \sum_{n,m}\; f(E)f(E+\omega)\; \delta(E-E_n)\delta(\omega-(E_m-E))\;dEd\omega.
\end{equation}
The diagonal contribution, $n=m$, gives the following after integrating over $E$,
\begin{equation}
    \sum_n \; f(E_n)f(E_n+\omega)\;\delta(\omega)\;d\omega
\end{equation}
which, once integrated over $\omega$, gives the long time average we discussed earlier. As we also mentioned, this contribution is the plateau of the spectral form factor. Therefore, to have sequence of observables in $N$ where the erratic part is normalized to order one, as we will see below, we also normalize $Z_{\mu,N}(\tau)$ by $\sqrt{\sum_n \; f(E_n)^2}$.
\begin{equation}
    z_{N}(\tau)= \frac{Z_{\mu,N}(\tau)}{\sqrt{\sum_n \; f(E_n)^2}}
\end{equation}
where we do not write $\mu$ as a subscript of $z$ for notational ease. The sum over the off diagonal terms in \eqref{promes} roughly counts the number of eigenvalues $E_n$ and eigenvalues that are far away from $E_n$ by an amount $\omega$, up to some weights. Thus, it includes any correlation, which is present generically, between $E$ and $E+\omega$. On the other hand, the contribution from the smooth bulk part that was discussed in the previous section does not include such correlations, as it is just the product of the densities of states at $E$ and $E+\omega$. However, since we have rescaled time, the contribution of the disconnected bulk contribution will be localized at $\tau=0$ in the large $N$ limit, since $e^{-S}t_{disc}\rightarrow 0$. Therefore, for any non zero $\tau$ that is $O(1)$, the regime we are exploring is not described by the bulk saddle we discussed in the previous section. 

For the energy scales, $E_{0}$, we have been considering, which grow with $N^2$ for $\mathcal{N}=4$ SYM for example, most of the energy eigen states are black holes states. That is, most of the contribution to $z_N(\tau)$ comes from black hole microstates. On the other hand, the interpretation of \cite{Shenker:2013pqa}\footnote{For operator algebraic version of this story see \cite{Bahiru:2025ujp}.} of computations like \cite{Dray:1984ha,Dray:1985yt} suggests that black holes are highly chaotic systems. For the case of the return amplitude, the property that the operators creating the states satisfy the eigenstate thermalization hypothesis implies that $|c_n|^2$'s are the sum of a smooth and a random part, thus leads to the same conclusion. In particular, if $G$ is the symmetry group of the boundary theory, then by Shur's lemma, the Hamiltonian is diagonal in blocks labeled by the representation $a$ of $G$. Within each sector,  the Hamiltonian that describes black hole microstates can be approximated, for large $N$, extremely well (up to exponentially small corrections) by a $e^{S_a}\cross e^{S_a}$ random matrix, where $S_a$ is the entropy of states in each sector. Thus, we expect $Z_{\mu,N}$ and $z_N(\tau)$ (which are given by the sum over the same quantities in each sector) to be well described by a certain deformed unitary random matrix model. The above sum,
\begin{equation}
    \sum_n f(E_n)^2 \sim e^{S(E_0)}.
\end{equation}
Thus, for $z_N(\tau)$ the plateau region of its long time average is normalized to one rather than being divergent in $N$. 

In the following, we will be mostly focusing on the microcanonical ensemble. however, the same arguments go, up to minor changes in the details, for the return amplitude of states we discussed above. Due to cancellation of the highly oscillating phases, we expect the mean of $z_N(\tau)$ to be near zero, while the bulk tells us that connected average is order 1. 
More generally, we can ask whether $Z_{\mu,N}(t)$ and $Z^{*}_{\mu,N+1}(t)$ are correlated from the bulk perspective. The $*$ is complex conjugation. Keeping $N$ very large (but finite), the bulk result of this correlation can be well approximated by the double cone geometry with an extra D-brane on one of the two cones. This computation is shown for the type IIB theory in AdS$_{5}\cross \mathbb{S}^5$ in \cite{Kudler-Flam:2026nzz} and is also present in \cite{Cotler:2022rud,Mahajan:2021maz}. The result of the computation implies that the correlation length is given by $\delta \sim 1/Nt$, beyond which the two variables can be considered independent of each other. 
Thus, we can assume that $z_N(\tau)$ is a random complex number that is not self averaging as we increase $N$ (at least for the regime of $\tau$ where the double cone geometry is the dominant contribution). In other words, there is no sense in which we can take standard large $N$ limit for $z_N(\tau)$. The standard large $N$ limit of $z_N(\tau)$ for $\tau>0$ does not exist since it is a wildly oscillatory observable in $N$. For self averaging observables, that is those observables whose oscillatory part compared to their mean decays very fast as we increase $N$, the standard large $N$ limit reproduces the bulk gravitational path integral result. However, this quantity is not self averaging and will require us to consider the generalized form of the limit, the ultralimit.  

As discussed in \cite{Bahiru:2026gjd}, we can take the ultralimit of $z_N(\tau)$ along any free ultrafilter, $p$, on $\mathbb{N}$ and it will be well defined.
\begin{equation}
    \lim_{N\rightarrow p}\;z_N(\tau)=z_p(\tau) \in \mathbb{C}\cup \{\infty\}.
\end{equation}
The point $z_p(\tau)$ is one limit point of the erratic sequence of complex numbers $(z_N(\tau))_{N\in\mathbb{N}}$, which is chosen by the choice of the free ultrafilter $p$. In particular, we can consider the space defined by taking the closure of the set of elements of the sequence $(z_N(\tau))_{N\in\mathbb{N}}$ and $z_p$ is an element of this space. Technically, this space is called the Gelfand spectrum of the the $C^*$-algebra generated by the sequence, modulo sequences that vanish at large $N$,
\begin{equation}
    \Delta(z) = \overline{\{z_N|N\in\mathbb{N}\}}
\end{equation}
On the other hand, each ultrafilter on $\mathbb{N}$ is an infinite collection of elements of the power set of natural numbers, and the collection of all ultrafilters on $\mathbb{N}$, denoted by $\beta\mathbb{N}$, can be shown to be much larger than the set of complex numbers (with the cardinality of $2^{2^{\aleph_0}}$ compared with the cardinality of the real or complex numbers, which is $2^{\aleph_0}$). Thus \cite{Bahiru:2026gjd} defined the notion of physically distinguishable ultrafilters. In this case, we say that two ultrafilters are physically distinguishable if and only if the above ultralimit does not give the same value. In other words, under the map from $\beta\mathbb{N}$ to $\Delta(z)$ defined by the ultralimit, if and only if $p$ and $q$ are two ultrafilters with the same image, then they are physically indistinguishable. Then we say that $p$ and $q$ correspond to the same physical free ultrafilter. 

The bulk gravitational path integral with multiple boundaries reproduces the average of products of $z_p$'s and $z_p^*$'s over some finite positive measure in this space of physically distinguishable free ultrafilters. 

In more precise terms, if one wants to compute the analytically continued (normalized as above) partition functions for $n$ copies of a holographic CFT, and the complex conjugated version for $m$ copies of the same CFT in AdS/CFT; the bulk wormhole path integral computes the following quantity;
\begin{equation}
   \overline{z_b(\tau)^n (z_b(\tau)^{*})^m} =  \int_{\mathcal{P}} \lim_{N\rightarrow p}z_N(\tau)^n (z_N(\tau)^{*})^m\; d\mu(p)= \int_{\mathcal{P}} z_p(\tau)^n (z_p(\tau)^{*})^m\; d\mu(p)
\end{equation}
where $\mathcal{P}$ is the space of physically distinguishable free ultrafilters (or physical free ultrafilters). It is not apriori clear what the measure $\mu(p)$ should be. However, we choose it so that it matches the bulk result, as is done for the measure of the ensemble of theories for the lower dimensional examples of AdS/CFT. In particular, in the present case, as we have discussed above, we have a map from the space of free ultrafilters to the Gelfand spectrum of $(z_{N}(\tau))_{N\in\mathbb{N}}$, i.e, $\Delta(z)$. There is a one to one correspondence between the space $\mathcal{P}$ and $\Delta(z)\subseteq \mathbb{C}\cup {\infty}$. Thus, we can think of $\mu(p)$ as a pullback measure from a measure in $\Delta(z)$, which is just a subset of complex numbers (and maybe infinity). That is,
\begin{equation}\label{measc}
     \overline{z_b(\tau)^n (z_b(\tau)^{*})^m} = \int_{\Delta(z)} z(\tau)^{n}\;(z(\tau)^{*})^m\; \rho(z)dz.
\end{equation}
where $z(\tau)$ is a complex valued function of $\tau$. To be more explicit, if $z(\tau)$ is the limit point associated with the physical free ultrafilter $p$, then the measure $d\mu(p)$ corresponds to the measure $\rho(z(\tau))dz$. 

As discussed in \cite{Saad:2018bqo}, for the regime $0<\tau<1$ and each symmetry sector, there is a bulk saddle that is expected to dominate, for example when $n=m=1$, which is the double cone geometry that we mentioned before. With our chosen normalization, we see that the contribution this connected wormhole for $n=m=1$ is
\begin{equation}\label{Gau}
     \overline{z_b(\tau)\;z_b(\tau)^{*}} \approx \tau
\end{equation}
as long as $0<\tau<1$. This bulk contribution is given by the same geometry as the eternal black hole geometry with periodically identified left and right  time \cite{Saad:2018bqo}. When $\tau=0$, the Euclidean black hole geometry where the Euclidean time is identified by the inverse temperature $\beta$ computes the boundary partition function. However, once $\beta$ is analytically continued, a connected bulk contribution is given by the double cone. In the large $N$ limit, the microcanonical thermofield double state can be thought of as a Gaussian superposition of states labeled by a mode called the time shift\footnote{These states are valued in the GNS Hilbert space of GFF operators that do not commute with the Hamiltonian \cite{Chandrasekaran:2022eqq}.}. The analytic continuation of $\beta$ in the partition function corresponds to the identification of this mode by $\tau$ and integrating over it, leading to the connected saddle above. The contribution of the bulk quantum fields can be shown to be $O(1)$ for large enough $\tau$ \cite{Chen:2023hra}.

More generally, when $n,m\neq 1$, the bulk contribution is expected to be a one that connects a given $z$ with a given $z^*$ as above, and if there are no equal number of $z$'s and $z^*$'s present, no such connection is possible \cite{Kudler-Flam:2026nzz}, much like the case for GUE (and also for circular unitary ensemble (CUE)). That is,
\begin{equation}\label{Gau2}
     \overline{z_b(\tau)^n (z_b(\tau)^{*})^m} \approx \delta_{n,m}\; n! \tau^n.
\end{equation}
The right hand sides of \eqref{Gau} and \eqref{Gau2} are exactly what we wrote above for CUE. For GUE, they are only approximately the same. In this case, instead of $\tau$ we have a slightly more complicated function \cite{Br_zin_1997},
\begin{equation}
  g(\tau) = \frac{\tau}{2}\sqrt{1-\big(\frac{\pi\tau}{4}\big)^2} + \frac{2}{\pi}\;\text{arcsin}(\pi\tau/4).
\end{equation}
In any case, the distribution given in \eqref{Gau2} implies the following density, $\rho(z)$ for \eqref{measc},
\begin{equation}\label{den1}
    \rho(z(\tau))= \frac{1}{\pi\tau}\; e^{-\frac{|z(\tau)|^2}{\tau}}.
\end{equation}
Thus with this choice of the measure, the average over physical free ultrafilters reproduces the ramp as, 
\begin{equation}
     \overline{z_b(\tau)^n (z_b(\tau)^{*})^m} = \frac{1}{\pi\tau}\int_{\mathbb{C}} z(\tau)^{n}\;(z(\tau)^{*})^m\;  e^{-\frac{|z(\tau)|^2}{\tau}}\;dz
\end{equation}
in the range $0<\tau<1$. For $\tau\geq 1$, there is no single bulk saddle known to reproduce a connected correlation (see \cite{Saad:2022kfe,Blommaert:2022lbh,Weber:2022sov,Saad:2019lba,Altland:2020ccq} to cite some among many attempts to account for these regime from the bulk). But from the statistical behavior $z_N$ we have discussed above, which is similar to GUE in each symmetry sector, there will be a plateau due to the diagonal terms in $z_N(\tau)z_N(-\tau)$. However, from the boundary perspective, the only change one needs to do to account for the plateau is to replace $\tau$ in the expression for $\rho(z(\tau))$ by a different function, $k(\tau)$, where
\begin{equation}
    k(\tau)= \text{min}(1,\tau).
\end{equation}
Thus more generally the average over physical free ultrafilters, for $\tau >0$, will give 
\begin{equation}\label{averult}
     \overline{z_b(\tau)^n (z_b(\tau)^{*})^m} = \frac{1}{\pi k(\tau)}\int_{\mathbb{C}} z(\tau)^{n}\;(z(\tau)^{*})^m\;  e^{-\frac{|z(\tau)|^2}{k(\tau)}}\;dz.
\end{equation}
From \eqref{averult}, our proposal that averaging over physical ultrafilters reproduces the connected gravitational path integral implies that, even though there is no one saddle that reproduces the plateau, it should be possible to reproduce it from the full bulk gravitational path integral defined appropriately (even though it is not yet completely clear how to actually implement it, formally, it is given as an integral over the space of complex metrics and other bulk fields on all manifolds with the $n+m$ boundaries, up to diff and other gauge redundancies, along the appropriate middle dimensional integration cycle where the path integral converges\footnote{See the last section of \cite{Witten:2021nzp} for a quick discussion on the integration cycle.}). 

\section{Alternative view on the measure}\label{altme}

Here we discuss some of the implications of our averaging procedure and the measure above with the density \eqref{den1} for the boundary theory. It depends on the use of structures similar to what are called the Gutzwiller trace formula \cite{gutzwiller1970energy,gutzwiller1971periodic,balian1972distribution} and the Hannay–Ozorio de Almeida Sum Rule \cite{hannay1984periodic}. These are known to be present in few body quantum mechanics  with sufficiently chaotic classical limit. The trace formula is also found in certain cases in QFT and many body lattice systems \cite{Dashen:1974ci,DiUbaldo:2023qli,Engl_2015,Dubertrand_2016}. See \cite{Muller:2026ynp} for a recent review, and the papers cited in the final section of the article. The consequences of these structures were first postulated for holographic CFT's, in a context very much similar to ours in \cite{Liu:2026fnd}. Our discussion below is slightly speculative and to a large part inspired by the discussions by this author.

The (Gutzwiller) trace formula can be understood by starting with the fact that the energy level density \eqref{discden} can be written in terms of the energy dependent (weighted) Green's function $G(E)$ (also known as the resolvent). The energy dependent Green's function is just the Fourier/Laplace transform of the usual transition amplitude, $\bra{\phi_1(\bar{x})}e^{iHt}\ket{\phi_2(\bar{x})}$. Since the transition amplitude is given by the field theory path integral with the given boundary conditions, $G(E)$ is the time integral of $e^{iEt}$ times the path integral defining the amplitude. 
\begin{equation}\label{reso}
    \rho(E) = -\frac{1}{\pi} \lim_{\epsilon\rightarrow0}\text{ Im Tr }f(E)G(E), \;\quad G(E)=\sum_{n}\frac{1}{E-E_n+i\epsilon}  
\end{equation}
where one uses the Sokhotski–Plemelj identity to $G(E)$ to recover $\rho(E)$. 

In the semiclassical limit, the Green's function can be approximated by the sum over classical solutions to the action of the path integral (with the given boundary conditions), weighted by $e^{iI_{cl,r}}$, where $I_{cl,r}$'s are the classical actions, and one loop determinant\footnote{Here we assume that this determinant can be regularized and rendered finite. In addition, there are additional numerical factors and phases. In particular, one with a phase factor called Morse index that depends on the classical solution}. Then $G(E)$ is computed using again the semiclassical approximation to $I_{cl,r} +Et$ for each solution $r$. This has the effect of restricting the sum over classical solutions to those solutions with energy $E$. Finally, we express the trace over the boundary conditions in \eqref{reso} again as a sum over classical solutions with their corresponding weights. These solutions have the condition that $\phi_1(\bar{x}) = \phi_2(\bar{x})$ due to the trace. However, because of the condition that they are classical solutions, the conjugate momenta on the two slices need to also be the same. For this reason, the resulting sum is over what are called periodic orbits. In addition to these, we also have contributions from direct orbits in field space, orbits with zero period. These give the integral of the local phase space density at energy $E$. 

Collecting everything together, the density is given in terms of orbits in field space as
\begin{equation}\label{GWT}
    \rho(E) \approx \rho_{smooth}(E) + \frac{f(E)}{2\pi}\sum_{\gamma} A_\gamma\; e^{iS_\gamma(E)} + c.c.
\end{equation}
where $\gamma$ denotes the periodic orbits and $S_\gamma$ are their `classical action' resulting from the several stationary phase approximations we have taken. Note that, since we have set $\hbar=1$, the classical limit actually corresponds to $S_\gamma$ being big. Therefore, in the semiclassical limit, the phases are highly oscillatory.  

If we try to apply the above arguments to the large $N$ limit of our holographic CFT setting, we immediately face several difficulties. The main difficulty being, for instance, we do not know if the saddles used at the several stages of stationary phase approximations exist or not. In particular, no saddles corresponding to the periodic orbits are known \cite{Liu:2026fnd}. Even if the saddles at different stages of the approximation exist, they have to be isolated, up to the zero modes associated with the symmetries, for the approximation to makes sense, which is not apriori clear. 

If we nonetheless assume that for large but finite $N$, structures similar to the Gutzwiller
trace formula, \eqref{GWT}, are also present in the black hole sector of the holographic CFT. In particular, the difference between the full density, \eqref{discden}, and the smooth density \eqref{smoothden}, can be approximated by a sum like in \eqref{GWT}. This sum is always possible and not unique, that is, we do not assume that the sum is over periodic orbits. Rather, we conjecture that a sum with certain properties that we will discuss below exists in this sector of the CFT. For $\tau>0$ the contribution to the connected correlation between $z_b(\tau)$ and $z_b(\tau)^*$ comes from this sum. Thus, the relevant contribution to \eqref{promes} can be approximated by,
\begin{equation}
     \frac{1}{4\pi^2}(f(E+\omega)f(E))\sum_{a,a'} A_aA_{a'}^*\; e^{i(S_a(E+\omega)-S_{a'}(E))}  +c.c.
\end{equation}   
where, now, we have replaced $\gamma$ by $a$ to denote that the sum is not necessarily over periodic orbits.

Since $\sigma$ for the microcanonical ensemble is $O(1)$, $\omega$ is $O(1)$ or smaller for the relevant energy levels, i.e, those in the window. On the other hand, $E$ grows with growing $N$, like $N^2 F$ for $\mathcal{N}=4$ SYM, with $F \sim O(1)$. Thus, we have $S_a(E+\omega)\approx S_a(E)+\omega S_a'(E)$ for large $N$. Thus we have,
\begin{equation}\label{oscg}
     \frac{1}{4\pi^2}\sum_{a,a'} A_aA_{a'}^*\; e^{i(S_a(E)-S_{a'}(E))} e^{i\omega S_a'(E)} +c.c.
\end{equation}  

This quantity is expected to not have a large $N$ limit. Following the properties of the Gutzwiller trace formula, we also expect that for $a\neq a'$, the phases involving $S_a$ and $S_{a'}$ oscillate wildly as we increase $N$. In other words, the phases $S_a(E)$ mod $2\pi$ corresponding to distinct terms are equidistributed and mutually uncorrelated as $N$ varies, apart from
degeneracies required by symmetry. The ultralimits will be well defined and we take the average over physical free ultrafilters to be such that,
\begin{align}
    \int_{\mathcal{P}}\lim_{N\rightarrow p} \sum_{a\neq a'} A_aA_{a'}^*\; e^{i(S_a(E)-S_{a'}(E))} e^{i\frac{\omega}{t_H} S_a'(E)}\;d\mu(p) =0.
\end{align}

For a single pair this follows from Weyl's equidistribution theorem (see section \ref{etb}). If, for instance, $S_a-S_{a'}\sim c N^2$ with $c/2\pi$ irrational. But for the full sum, in which the number of terms in the sum can grow with $N$ or faster, it is an assumption. It is analogous to the diagonal approximation for the double sum of periodic orbits \cite{Berry1985}, with the average over energy replaced by the average over $N$.

We have written above $e^{i\frac{\omega}{t_H} S_a'(E)}$ and not $e^{i\omega S'_{a}(E)}$ inside the integral. The reason is the following, The connected correlation function is computed for rescaled time scale $\tau$ and not $t$. Thus, in the full integral including the phase involving the energy level differences, we substitute $i\omega t$ by $i\omega t_H\tau$, and redefine $\omega t_H$ by $\omega $. 

 Thus only the $a=a'$ terms survive and we have,
\begin{align*}
    \overline{z_b(\tau)\;z_b(\tau)^{*}}&= \\& \int \lim_{N\rightarrow p}\frac{\mathcal{M}}{4\pi^2}\int \frac{d\omega}{t_H}\; e^{i\omega \tau} \int dE\; f(E+\frac{\omega}{t_H})f(E)\sum_a \big(|A_a|^2 e^{i\frac{\omega}{t_H} S'_a(E)} + c.c.\big)\;d\mu(p).
\end{align*}
The normalization is given by $\mathcal{M}^{-1} =\sum_{n}f(E_n)^2 \approx \frac{t_H}{2\pi}\int dE f(E)^2$. 

Looking at the integral over $\omega$ we find that, for large $N$, it can be approximated by,
\begin{equation}
   \frac{2\pi}{t_H}\int dE\; f(E)^2\;  \sum_a |A_a|^2 \delta(\tau-\frac{S'_a}{t_H}),
\end{equation}
for $\tau>0$. Therefore,
\begin{equation}
     \overline{z_b(\tau)\;z_b(\tau)^{*}} = \int \lim_{N\rightarrow p} \;\frac{1}{t_H} \sum_a |A_a|^2 \delta(\tau-\frac{S'_a}{t_H})\;d\mu(p).
\end{equation}
Thus the fact that 
\begin{equation}
     \overline{z_b(\tau)\;z_b(\tau)^{*}} = \text{min}(1,\tau)
\end{equation}
implies that the $A_a$'s are such that, with the measure $\mu(p)$ we have already chosen above,
\begin{equation}
    \int \lim_{N\rightarrow p} \; \sum_a \frac{|A_a|^2}{t_H} \delta(\tau-\frac{S'_a}{t_H})\;d\mu(p)=\text{min}(1,\tau).
\end{equation}
This condition is analogous to the Hannay–Ozorio de Almeida Sum Rule for $\tau<1$ and is due to the discreteness of the energy levels for $\tau>1$.

\acknowledgments

 I want to `thank' Claude for useful comments on the draft and making the reference search efficient on the technical background of the work. This work is supported by the Israel Science Foundation (ISF) Grants No. 3191/23 and No. 2916/24, and by the United States-Israel Binational Science Foundation (BSF) Grant No. 2034142.




\bibliographystyle{JHEP}
\bibliography{biblio}

@article{Maldacena:2001kr,
    author = "Maldacena, Juan Martin",
    title = "{Eternal black holes in anti-de Sitter}",
    eprint = "hep-th/0106112",
    archivePrefix = "arXiv",
    reportNumber = "NSF-ITP-01-59",
    doi = "10.1088/1126-6708/2003/04/021",
    journal = "JHEP",
    volume = "04",
    pages = "021",
    year = "2003"
}

@article{Cotler:2016fpe,
    author = "Cotler, Jordan S. and Gur-Ari, Guy and Hanada, Masanori and Polchinski, Joseph and Saad, Phil and Shenker, Stephen H. and Stanford, Douglas and Streicher, Alexandre and Tezuka, Masaki",
    title = "{Black Holes and Random Matrices}",
    eprint = "1611.04650",
    archivePrefix = "arXiv",
    primaryClass = "hep-th",
    reportNumber = "SU-ITP-16-19, SU-ITP-16/19, YITP-16-124",
    doi = "10.1007/JHEP05(2017)118",
    journal = "JHEP",
    volume = "05",
    pages = "118",
    year = "2017",
    note = "[Erratum: JHEP 09, 002 (2018)]"
}

@article{Festuccia:2006sa,
    author = "Festuccia, Guido and Liu, Hong",
    title = "{The Arrow of time, black holes, and quantum mixing of large N Yang-Mills theories}",
    eprint = "hep-th/0611098",
    archivePrefix = "arXiv",
    reportNumber = "MIT-CTP-3783, MIT CTP-3783",
    doi = "10.1088/1126-6708/2007/12/027",
    journal = "JHEP",
    volume = "12",
    pages = "027",
    year = "2007"
}

@article{Gibbons:1977mu,
    author = "Gibbons, G. W. and Hawking, S. W.",
    title = "{Cosmological Event Horizons, Thermodynamics, and Particle Creation}",
    doi = "10.1103/PhysRevD.15.2738",
    journal = "Phys. Rev. D",
    volume = "15",
    pages = "2738--2751",
    year = "1977"
}

@article{Hawking:1982dh,
    author = "Hawking, S. W. and Page, Don N.",
    title = "{Thermodynamics of Black Holes in anti-De Sitter Space}",
    reportNumber = "PRINT-83-0019 (CAMBRIDGE)",
    doi = "10.1007/BF01208266",
    journal = "Commun. Math. Phys.",
    volume = "87",
    pages = "577",
    year = "1983"
}

@article{Witten:1998zw,
    author = "Witten, Edward",
    editor = "Bergstrom, L. and Lindstrom, U.",
    title = "{Anti-de Sitter space, thermal phase transition, and confinement in gauge theories}",
    eprint = "hep-th/9803131",
    archivePrefix = "arXiv",
    reportNumber = "IASSNS-HEP-98-21",
    doi = "10.4310/ATMP.1998.v2.n3.a3",
    journal = "Adv. Theor. Math. Phys.",
    volume = "2",
    pages = "505--532",
    year = "1998"
}

@article{Barbon:2026tri,
    author = "Barb{\'o}n, Jos{\'e} L. F. and Velasco-Aja, Eduardo",
    title = "{AdS Black Holes Are Short-Lived inside the Spectral Form Factor}",
    eprint = "2607.21704",
    archivePrefix = "arXiv",
    primaryClass = "hep-th",
    month = "7",
    year = "2026"
}

@article{Brown:1992bq,
    author = "Brown, J. David and York, Jr., James W.",
    title = "{The Microcanonical functional integral. 1. The Gravitational field}",
    eprint = "gr-qc/9209014",
    archivePrefix = "arXiv",
    reportNumber = "IFP-441-UNC, TAR-028-UNC",
    doi = "10.1103/PhysRevD.47.1420",
    journal = "Phys. Rev. D",
    volume = "47",
    pages = "1420--1431",
    year = "1993"
}

@article{Marolf:2018ldl,
    author = "Marolf, Donald",
    title = "{Microcanonical Path Integrals and the Holography of small Black Hole Interiors}",
    eprint = "1808.00394",
    archivePrefix = "arXiv",
    primaryClass = "hep-th",
    doi = "10.1007/JHEP09(2018)114",
    journal = "JHEP",
    volume = "09",
    pages = "114",
    year = "2018"
}

@article{Saad:2018bqo,
    author = "Saad, Phil and Shenker, Stephen H. and Stanford, Douglas",
    title = "{A semiclassical ramp in SYK and in gravity}",
    eprint = "1806.06840",
    archivePrefix = "arXiv",
    primaryClass = "hep-th",
    month = "6",
    year = "2018"
}

@article{Bahiru:2023zlc,
    author = "Bahiru, Eyoab and Belin, Alexandre and Papadodimas, Kyriakos and Sarosi, Gabor and Vardian, Niloofar",
    title = "{Holography and localization of information in quantum gravity}",
    eprint = "2301.08753",
    archivePrefix = "arXiv",
    primaryClass = "hep-th",
    reportNumber = "CERN-TH-2023-003",
    doi = "10.1007/JHEP05(2024)261",
    journal = "JHEP",
    volume = "05",
    pages = "261",
    year = "2024"
}

@article{Bahiru:2026gjd,
    author = "Bahiru, Eyoab",
    title = "{AdS/CFT, Ultralimits and Baby universes}",
    eprint = "2608.27563",
    archivePrefix = "arXiv",
    primaryClass = "hep-th",
    month = "8",
    year = "2026"
}

@article{Bahiru:2025ujp,
    author = "Bahiru, Eyoab",
    title = "{Algebraic traversable wormholes}",
    eprint = "2508.13283",
    archivePrefix = "arXiv",
    primaryClass = "hep-th",
    doi = "10.1007/JHEP11(2026)051",
    journal = "JHEP",
    volume = "11",
    pages = "051",
    year = "2026"
}

@article{Shenker:2013pqa,
    author = "Shenker, Stephen H. and Stanford, Douglas",
    title = "{Black holes and the butterfly effect}",
    eprint = "1306.0622",
    archivePrefix = "arXiv",
    primaryClass = "hep-th",
    reportNumber = "SU-ITP-13-08",
    doi = "10.1007/JHEP03(2014)067",
    journal = "JHEP",
    volume = "03",
    pages = "067",
    year = "2014"
}

@article{Dray:1985yt,
    author = "Dray, Tevian and 't Hooft, Gerard",
    title = "{The Effect of Spherical Shells of Matter on the Schwarzschild Black Hole}",
    reportNumber = "Print-85-0107 (IAS,PRINCETON)",
    doi = "10.1007/BF01215912",
    journal = "Commun. Math. Phys.",
    volume = "99",
    pages = "613--625",
    year = "1985"
}

@article{Dray:1984ha,
    author = "Dray, Tevian and 't Hooft, Gerard",
    title = "{The Gravitational Shock Wave of a Massless Particle}",
    reportNumber = "Print-84-0773 (UTRECHT)",
    doi = "10.1016/0550-3213(85)90525-5",
    journal = "Nucl. Phys. B",
    volume = "253",
    pages = "173--188",
    year = "1985"
}

@article{Kudler-Flam:2026nzz,
    author = "Kudler-Flam, Jonah and Witten, Edward",
    title = "{Wormholes and Averaging over N}",
    eprint = "2605.15180",
    archivePrefix = "arXiv",
    primaryClass = "hep-th",
    month = "5",
    year = "2026"
}

@article{Cotler:2022rud,
    author = "Cotler, Jordan and Jensen, Kristan",
    title = "{A precision test of averaging in AdS/CFT}",
    eprint = "2205.12968",
    archivePrefix = "arXiv",
    primaryClass = "hep-th",
    doi = "10.1007/JHEP11(2022)070",
    journal = "JHEP",
    volume = "11",
    pages = "070",
    year = "2022"
}

@article{Mahajan:2021maz,
    author = "Mahajan, Raghu and Marolf, Donald and Santos, Jorge E.",
    title = "{The double cone geometry is stable to brane nucleation}",
    eprint = "2104.00022",
    archivePrefix = "arXiv",
    primaryClass = "hep-th",
    doi = "10.1007/JHEP09(2021)156",
    journal = "JHEP",
    volume = "09",
    pages = "156",
    year = "2021"
}

@article{Chandrasekaran:2022eqq,
    author = "Chandrasekaran, Venkatesa and Penington, Geoff and Witten, Edward",
    title = "{Large N algebras and generalized entropy}",
    eprint = "2209.10454",
    archivePrefix = "arXiv",
    primaryClass = "hep-th",
    doi = "10.1007/JHEP04(2023)009",
    journal = "JHEP",
    volume = "04",
    pages = "009",
    year = "2023"
}

@article{Chen:2023hra,
    author = "Chen, Yiming and Ivo, Victor and Maldacena, Juan",
    title = "{Comments on the double cone wormhole}",
    eprint = "2310.11617",
    archivePrefix = "arXiv",
    primaryClass = "hep-th",
    doi = "10.1007/JHEP04(2024)124",
    journal = "JHEP",
    volume = "04",
    pages = "124",
    year = "2024"
}

@article{Br_zin_1997,
   title={Spectral form factor in a random matrix theory},
   volume={55},
   ISSN={1095-3787},
   url={http://dx.doi.org/10.1103/PhysRevE.55.4067},
   DOI={10.1103/physreve.55.4067},
   number={4},
   journal={Physical Review E},
   publisher={American Physical Society (APS)},
   author={Brézin, E. and Hikami, S.},
   year={1997},
   month=Apr, pages={4067–4083} }

@article{Saad:2022kfe,
    author = "Saad, Phil and Stanford, Douglas and Yang, Zhenbin and Yao, Shunyu",
    title = "{A convergent genus expansion for the plateau}",
    eprint = "2210.11565",
    archivePrefix = "arXiv",
    primaryClass = "hep-th",
    doi = "10.1007/JHEP09(2024)033",
    journal = "JHEP",
    volume = "09",
    pages = "033",
    year = "2024"
}

@article{Blommaert:2022lbh,
    author = "Blommaert, Andreas and Kruthoff, Jorrit and Yao, Shunyu",
    title = "{An integrable road to a perturbative plateau}",
    eprint = "2208.13795",
    archivePrefix = "arXiv",
    primaryClass = "hep-th",
    doi = "10.1007/JHEP04(2023)048",
    journal = "JHEP",
    volume = "04",
    pages = "048",
    year = "2023"
}

@article{Weber:2022sov,
    author = "Weber, Torsten and Haneder, Fabian and Richter, Klaus and Urbina, Juan Diego",
    title = "{Constraining Weil{\textendash}Petersson volumes by universal random matrix correlations in low-dimensional quantum gravity}",
    eprint = "2208.13802",
    archivePrefix = "arXiv",
    primaryClass = "hep-th",
    doi = "10.1088/1751-8121/acc8a5",
    journal = "J. Phys. A",
    volume = "56",
    number = "20",
    pages = "205206",
    year = "2023"
}

@article{Saad:2019lba,
    author = "Saad, Phil and Shenker, Stephen H. and Stanford, Douglas",
    title = "{JT gravity as a matrix integral}",
    eprint = "1903.11115",
    archivePrefix = "arXiv",
    primaryClass = "hep-th",
    month = "3",
    year = "2019"
}

@article{Altland:2020ccq,
    author = "Altland, Alexander and Sonner, Julian",
    title = "{Late time physics of holographic quantum chaos}",
    eprint = "2008.02271",
    archivePrefix = "arXiv",
    primaryClass = "hep-th",
    doi = "10.21468/SciPostPhys.11.2.034",
    journal = "SciPost Phys.",
    volume = "11",
    pages = "034",
    year = "2021"
}

@article{gutzwiller1970energy,
  title={Energy spectrum according to classical mechanics},
  author={Gutzwiller, Martin C},
  journal={Journal of Mathematical Physics},
  volume={11},
  number={6},
  pages={1791--1806},
  year={1970},
  publisher={American Institute of Physics}
}

@article{gutzwiller1971periodic,
  title={Periodic orbits and classical quantization conditions},
  author={Gutzwiller, Martin C},
  journal={Journal of Mathematical Physics},
  volume={12},
  number={3},
  pages={343--358},
  year={1971},
  publisher={American Institute of Physics}
}

@article{balian1972distribution,
  title={Distribution of eigenfrequencies for the wave equation in a finite domain: III. Eigenfrequency density oscillations},
  author={Balian, Roger and Bloch, Claude},
  journal={Annals of physics},
  volume={69},
  number={1},
  pages={76--160},
  year={1972},
  publisher={Elsevier}
}

@article{hannay1984periodic,
  title={Periodic orbits and a correlation function for the semiclassical density of states},
  author={Hannay, John H and De Almeida, AM Ozorio},
  journal={Journal of Physics A: Mathematical and General},
  volume={17},
  number={18},
  pages={3429--3440},
  year={1984}
}

@article{Muller:2026ynp,
    author = {M{\"u}ller, Sebastian and Sieber, Martin},
    title = "{Semiclassical periodic-orbit theory for quantum spectra}",
    eprint = "2605.19019",
    archivePrefix = "arXiv",
    primaryClass = "quant-ph",
    month = "5",
    year = "2026"
}

@article{Dashen:1974ci,
    author = "Dashen, Roger F. and Hasslacher, Brosl and Neveu, Andre",
    title = "{Nonperturbative Methods and Extended Hadron Models in Field Theory 1. Semiclassical Functional Methods}",
    reportNumber = "COO-2220-027, FERMILAB-PUB-74-083-THY, FERMILAB-PUB-74-083-T",
    doi = "10.1103/PhysRevD.10.4114",
    journal = "Phys. Rev. D",
    volume = "10",
    pages = "4114",
    year = "1974"
}

@article{DiUbaldo:2023qli,
    author = "Di Ubaldo, Gabriele and Perlmutter, Eric",
    title = "{AdS$_{3}$/RMT$_{2}$ duality}",
    eprint = "2307.03707",
    archivePrefix = "arXiv",
    primaryClass = "hep-th",
    doi = "10.1007/JHEP12(2023)179",
    journal = "JHEP",
    volume = "12",
    pages = "179",
    year = "2023"
}

@article{Engl_2015,
   title={Periodic mean-field solutions and the spectra of discrete bosonic fields: Trace formula for Bose-Hubbard models},
   volume={92},
   ISSN={1550-2376},
   url={http://dx.doi.org/10.1103/PhysRevE.92.062907},
   DOI={10.1103/physreve.92.062907},
   number={6},
   journal={Physical Review E},
   publisher={American Physical Society (APS)},
   author={Engl, Thomas and Urbina, Juan Diego and Richter, Klaus},
   year={2015},
   month=Dec }

@article{Dubertrand_2016,
   title={Spectral statistics of chaotic many-body systems},
   volume={18},
   ISSN={1367-2630},
   url={http://dx.doi.org/10.1088/1367-2630/18/3/033009},
   DOI={10.1088/1367-2630/18/3/033009},
   number={3},
   journal={New Journal of Physics},
   publisher={IOP Publishing},
   author={Dubertrand, Rémy and Müller, Sebastian},
   year={2016},
   month=Mar, pages={033009} }

@article{Liu:2026fnd,
    author = "Liu, Hong",
    title = "{Ramp, Plateau, and Wormholes without Averaging, and Hyper-non-perturbative Structures in Gravity}",
    eprint = "2608.02743",
    archivePrefix = "arXiv",
    primaryClass = "hep-th",
    reportNumber = "MIT-CTP/6074",
    month = "8",
    year = "2026"
}

@article{Witten:2021nzp,
    author = "Witten, Edward",
    title = "{A Note On Complex Spacetime Metrics}",
    eprint = "2111.06514",
    archivePrefix = "arXiv",
    primaryClass = "hep-th",
    month = "11",
    year = "2021"
}

@article{Berry1985,
  author  = {Berry, Michael Victor},
  title   = {Semiclassical theory of spectral rigidity},
  journal = {Proceedings of the Royal Society of London. A. Mathematical and Physical Sciences},
  year    = {1985},
  volume  = {400},
  number  = {1819},
  pages   = {229--251},
  doi     = {10.1098/rspa.1985.0078}
}

@article{Kontsevich:2021dmb,
    author = "Kontsevich, Maxim and Segal, Graeme",
    title = "{Wick Rotation and the Positivity of Energy in Quantum Field Theory}",
    eprint = "2105.10161",
    archivePrefix = "arXiv",
    primaryClass = "hep-th",
    doi = "10.1093/qmath/haab027",
    journal = "Quart. J. Math. Oxford Ser.",
    volume = "72",
    number = "1-2",
    pages = "673--699",
    year = "2021"
}

@article{Cooper_2019,
   title={Black hole microstate cosmology},
   volume={2019},
   ISSN={1029-8479},
   url={http://dx.doi.org/10.1007/JHEP07(2019)065},
   DOI={10.1007/jhep07(2019)065},
   number={7},
   journal={Journal of High Energy Physics},
   publisher={Springer Science and Business Media LLC},
   author={Cooper, Sean and Rozali, Moshe and Swingle, Brian and Van Raamsdonk, Mark and Waddell, Christopher and Wakeham, David},
   year={2019},
   month=July }

@article{Balasubramanian:2022gmo,
    author = "Balasubramanian, Vijay and Lawrence, Albion and Magan, Javier M. and Sasieta, Martin",
    title = "{Microscopic Origin of the Entropy of Black Holes in General Relativity}",
    eprint = "2212.02447",
    archivePrefix = "arXiv",
    primaryClass = "hep-th",
    doi = "10.1103/PhysRevX.14.011024",
    journal = "Phys. Rev. X",
    volume = "14",
    number = "1",
    pages = "011024",
    year = "2024"
}

@article{Schlenker:2022dyo,
    author = "Schlenker, Jean-Marc and Witten, Edward",
    title = "{No ensemble averaging below the black hole threshold}",
    eprint = "2202.01372",
    archivePrefix = "arXiv",
    primaryClass = "hep-th",
    doi = "10.1007/JHEP07(2022)143",
    journal = "JHEP",
    volume = "07",
    pages = "143",
    year = "2022"
}

@article{Antonini:2023hdh,
    author = "Antonini, Stefano and Sasieta, Martin and Swingle, Brian",
    title = "{Cosmology from random entanglement}",
    eprint = "2307.14416",
    archivePrefix = "arXiv",
    primaryClass = "hep-th",
    doi = "10.1007/JHEP11(2023)188",
    journal = "JHEP",
    volume = "11",
    pages = "188",
    year = "2023"
}

@article{Papadodimas_2015,
   title={Local Operators in the Eternal Black Hole},
   volume={115},
   ISSN={1079-7114},
   url={http://dx.doi.org/10.1103/PhysRevLett.115.211601},
   DOI={10.1103/physrevlett.115.211601},
   number={21},
   journal={Physical Review Letters},
   publisher={American Physical Society (APS)},
   author={Papadodimas, Kyriakos and Raju, Suvrat},
   year={2015},
   month=Nov }

@article{Coleman:1988cy,
    author = "Coleman, Sidney R.",
    title = "{Black holes as red herrings: Topological fluctuations and the loss of quantum coherence}",
    reportNumber = "HUTP-88/A008",
    doi = "10.1016/0550-3213(88)90110-1",
    journal = "Nucl. Phys. B",
    volume = "307",
    pages = "867--882",
    year = "1988"
}

@article{Klebanov:1988eh,
    author = "Klebanov, Igor R. and Susskind, Leonard and Banks, Tom",
    title = "{Wormholes and the Cosmological Constant}",
    reportNumber = "SLAC-PUB-4705",
    doi = "10.1016/0550-3213(89)90538-5",
    journal = "Nucl. Phys. B",
    volume = "317",
    pages = "665--692",
    year = "1989"
}

@article{Giddings:1988cx,
  author  = {Giddings, Steven B. and Strominger, Andrew},
  title   = {{Loss of Incoherence and Determination of Coupling
             Constants in Quantum Gravity}},
  journal = {Nucl. Phys. B},
  volume  = {307},
  pages   = {854--866},
  year    = {1988},
  doi     = {10.1016/0550-3213(88)90109-5}
}

@article{Marolf:2020xie,
  author        = {Marolf, Donald and Maxfield, Henry},
  title         = {{Transcending the ensemble: baby universes, spacetime
                   wormholes, and the order and disorder of black hole
                   information}},
  journal       = {JHEP},
  volume        = {08},
  pages         = {044},
  year          = {2020},
  eprint        = {2002.08950},
  archivePrefix = {arXiv},
  primaryClass  = {hep-th},
  doi           = {10.1007/JHEP08(2020)044}
}
\end{document}